*Article*

# 3D Obstacle-Aware Mobile Integrated Access and Backhaul Deployment for Seaports with OAI Calibration

**Paulo Furtado Correia[*], André Coelho and Manuel Ricardo**

INESC TEC, Faculdade de Engenharia, Universidade do Porto, Portugal.
* Correspondence: paulo.j.correia@inesctec.pt

**Abstract:** Industrial environments such as seaports pose significant challenges to wireless communications due to dense obstacles and severe propagation impairments. This limits the effectiveness of conventional fixed base-station deployments. This work investigates terrestrial Mobile Integrated Access and Backhaul (MIAB) nodes as a flexible solution to enhance connectivity in obstruction-rich environments. We propose a three-dimensional obstacle-aware optimisation framework that jointly determines MIAB positioning, user association, and radio resource allocation. The problem is formulated as a mixed-integer nonlinear optimisation model and solved using a Genetic Algorithm, integrating realistic physical-layer modelling and protocol-overhead calibration supported by OpenAirInterface experimentation. Results show that MIAB deployment can increase user capacity by up to 350% in infrastructure-sparse and high-obstacle-density scenarios. Furthermore, comparative analysis of Round-Robin and Weighted Round-Robin schedulers highlights the importance of adaptive backhaul resource allocation, with the latter improving service delivery for specialised industrial teams. The findings provide practical insights into cost-efficient, autonomous, and context-aware network-deployment strategies for future 6G-enabled environments.

## 1. Introduction

Industrial environments increasingly require wireless networks capable of providing high reliability, low latency, and high capacity. Modern seaports exemplify these requirements, functioning as highly automated and safety-critical environments where human operators, heavy machinery, autonomous vehicles, and dense sensor networks require continuous and dependable communications across large operational areas.

However, seaports represent particularly challenging conditions for wireless connectivity. Their landscapes are dominated by vast metallic container stacks, cranes, and vessels that create different types of obstruction patterns. These structures introduce severe shadowing, fading, and frequent non-line-of-sight (NLoS) conditions, which significantly degrade the performance of legacy architectures relying solely on fixed gNodeBs, including Fixed Integrated Access and Backhaul (FIAB) base stations.

While 5G introduced Integrated Access and Backhaul (IAB) to reduce dependence on fibre-optic infrastructure, future 6G systems are expected to extend this concept by enabling mobility and context awareness within the network itself. Mobile IAB (MIAB) nodes mounted on autonomous vehicles can be deployed on demand to mitigate shadowing, restore coverage, and provide temporary capacity boosts for operational teams such as maintenance crews, first responders, and clusters of automated guided vehicles [10].

The main challenge is the joint optimisation of MIAB placement, user association, and resource allocation in a complex three-dimensional environment with strict backhaul constraints.

This work proposes a unified contribution to the capacity-driven deployment and scheduling of mobile IAB nodes in complex, obstruction-rich environments, applied to the geographical area of Terminal XXI at the Sines seaport. A three-dimensional optimisation framework is introduced for positioning a mobile IAB node to maximise aggregate network capacity under realistic 3GPP-based Line-of-Sight (LoS)/NLoS propagation and user-centric deployment. The approach is extended to joint mobile IAB node positioning and scheduler selection, explicitly accounting for user association and backhaul capacity constraints in obstacle-rich conditions, and further refined into a 6G-oriented mobile IAB node deployment and scheduling scheme whose channel-configuration assumptions are calibrated via OpenAirInterface-based assessment. The following sections address the model formulation, optimisation strategy, and performance evaluation conducted using real-world seaport topologies.

## 2. System Model

### *2.1. Overview*

The system is modelled as a three-dimensional wireless network comprising fixed IAB nodes (FIABs), mobile IAB nodes (MIABs), user equipments (UEs), and physical obstacles representing container structures, as shown in Figure 1. The environment is defined in a Cartesian coordinate system, where obstacles are modelled as cuboids to enable deterministic geometric analysis of links obstruction. Each communication link is classified as LoS or NLoS based on whether the direct three-dimensional propagation path between transmitter and receiver intersects any obstacle.

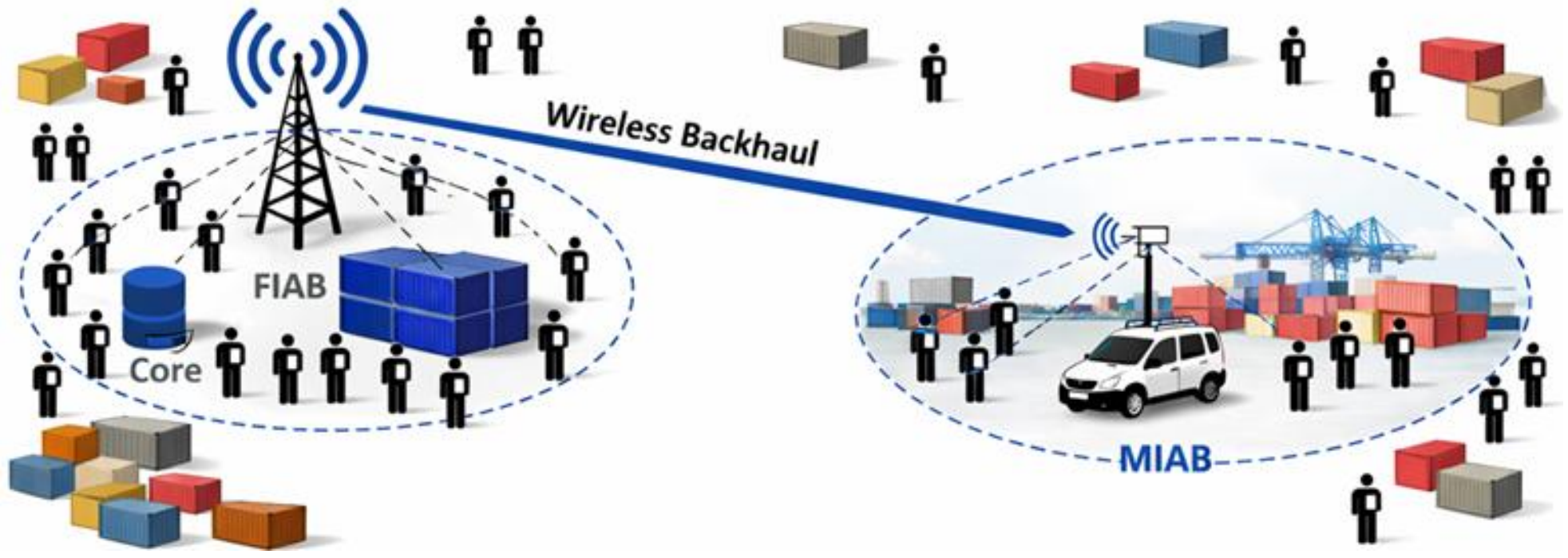

**Figure 1.** 3D scenario in Terminal XXI (Port of Sines). Illustration of FIAB, MIAB, and UEs with container obstacles, highlighting links which may be under deterministic shadowing conditions.

Signal propagation follows standardised 3GPP Urban Micro (UMi) path-loss model specified in [7]. The detailed three-dimensional environment model of Terminal XXI at the Port of Sines was developed and validated in [9] with respect to reference area A0. The resulting Signal-to-Interference-plus-Noise Ratio (SINR) is mapped to spectral efficiency using a validated physical-layer abstraction model derived from the ns-3 simulator [5]. This model relies on an attenuated and truncated Shannon bound, consistent with established ns-3-based approaches [4,8]. This ensures that achievable data rates reflect realistic modulation and coding scheme (MCS) constraints.

### *2.2. Problem Formulation*

The MIAB deployment problem is formulated as a Mixed-Integer Nonlinear Programming (MINLP) model [5–6], jointly optimising MIAB positioning, user association, and resource allocation under propagation and backhaul constraints. The conceptual structure of the optimisation is illustrated in Figure 2.

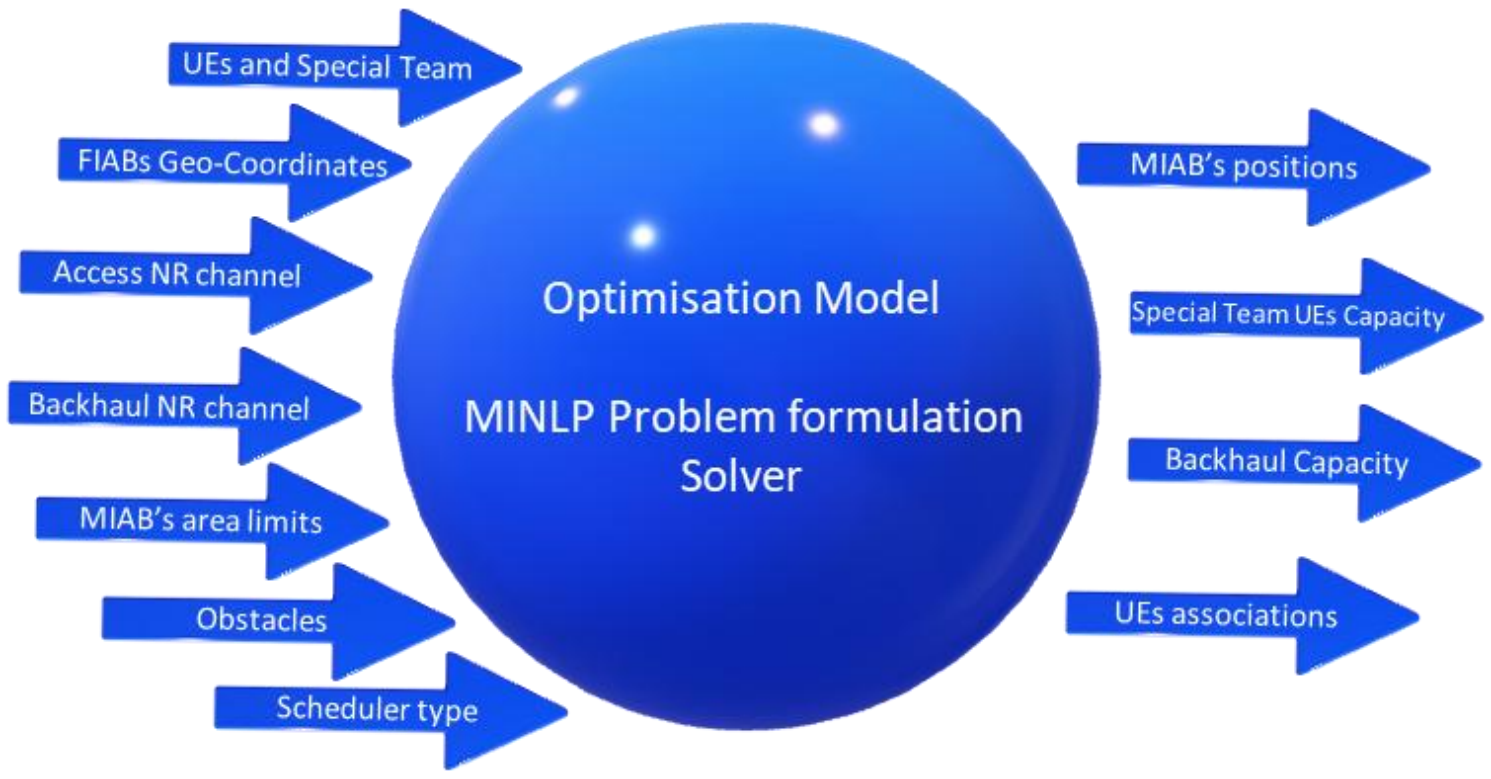

**Figure 2.** Illustration of the proposed optimisation workflow, which integrates input parameters (topology, UEs, obstacles, scheduler type, and NR channel parameters), into a GA-based MINLP optimisation process to jointly optimise MIAB positioning, UEs and backhaul associations, and capacities, capturing the relationship between spatial deployment and network performance.

Let $U$, $M$, and $F$ denote the sets of user equipments (UEs), MIAB nodes, and fixed IAB nodes (FIABs), respectively. The optimisation variables include the continuous three-dimensional spatial coordinates of MIAB nodes, the binary association variables between UEs and serving nodes, and the binary backhaul association variables between MIABs and FIABs, together with additional variables required to ensure feasibility under 3GPP-compliant propagation models.

The objective is to maximise the aggregate application-layer capacity delivered to the mission-critical operational team, expressed as:

$$\text{Max} \quad \sum_{u \in U} R_u$$

where $R_u$ denotes the achievable rate of $UE_u$, and $U$ represents the set of users of the mission-critical operational team. The optimisation is subject to the following constraints:

- User and MIAB association constraint: each UE must be associated with exactly one serving node (either a FIAB or a MIAB), and each MIAB must be associated with exactly one FIAB.
- Backhaul capacity constraint: the total traffic served by each MIAB must not exceed the throughput of its wireless backhaul link.
- Propagation constraint: achievable rates depend on SINR values derived from 3GPP-compliant path-loss models, accounting for LoS and NLoS conditions.

- Spatial constraint: MIAB positions must lie within the feasible deployment region defined by the environment.

This formulation captures the strong coupling between spatial deployment and radio resource allocation, which is particularly relevant in obstruction-rich environments such as Terminal XXI.

Due to the combinatorial nature of the joint optimisation problem, the non-linear propagation effects, and the fact that MIAB placement is optimised over a continuous spatial domain rather than a predefined discrete grid, exact optimisation methods become computationally intractable. To address this, a Genetic Algorithm (GA) is employed to explore the solution space efficiently. Operating directly in the continuous three-dimensional search space, the GA evolves a population of candidate configurations through selection, crossover, and mutation, enabling the identification of near-optimal MIAB placements and associations that maximise the application-layer network capacity while satisfying all constraints [6].

### *2.3. Scheduling Strategies and Radio Resource Management*

Two MAC-layer scheduling strategies are considered: Round-Robin (RR) and Weighted Round-Robin (WRR). The first provides equal resource allocation across all links associated with a node, ensuring per-slot fairness but disregarding traffic demand. In contrast, the second allocates resources proportionally to user demand, thereby approximating demand-aware fairness and enabling the prioritisation of specific users, such as operational teams, whenever the backhaul link can sustain the resulting aggregate load. Both scheduling mechanisms operate at the access and backhaul levels of each FIAB, directly influencing the end-to-end throughput experienced by the UEs. Nevertheless, from the MIAB perspective, the distinction between RR and WRR is effectively immaterial: MIABs do not perform backhaul scheduling themselves, as they rely entirely on the FIABs for backhaul connectivity. Consequently, MIABs only experience the scheduling decisions applied upstream at the FIAB, and their own access-side behaviour remains unaffected by the choice of scheduler.

### *2.4. Experimental Calibration*

The analytical model is calibrated using an OpenAirInterface (OAI) testbed following the methodology in [9]. The setup comprises a FIAB operating as the IAB-Donor and a MIAB acting as the IAB-Node, interconnected through an NR backhaul link emulated via OAI’s RF simulator. A customised Python script configures the FIAB, MIAB and one or two UEs with Cartesian coordinates and applies 3GPP-compliant UMi path-loss and transmission-power parameters, ensuring consistency between the analytical and experimental environments.

Application-layer throughput is measured using iPerf, with the server running in the core network namespace and clients within the UE namespaces. Protocol overhead is quantified across the PHY, MAC and upper layers using Tshark/Wireshark. For the backhaul interface, the encapsulation chain (inner UDP/IP, GTP-U, outer UDP/IP and Ethernet) introduces approximately 5.3% overhead, while the access interface contributes around 2.7%. These values complement the PHY/MAC overhead factor ($\approx 0.1973$) derived from 3GPP specifications and are incorporated into the analytical capacity expressions.

For each scenario, the MIAB coordinates and UE associations used in the analytical model are replicated in the emulator, enabling direct comparison between measured iPerf throughput and predicted capacity. As demonstrated in [9], deviations typically remain within $\pm$ 2%, confirming that the calibrated model accurately reflects the behaviour of standards-compliant, 6G-ready IAB hardware under realistic access and backhaul conditions.

## 3. Main Results and Discussion

The results show that deploying a terrestrial MIAB node substantially enhances network capacity, consistent with findings in [2, 5-6], and particularly in the infrastructure-sparse areas of Terminal XXI defined in [9]. In most challenging zones, where a single FIAB donor cannot provide adequate coverage, the MIAB effectively bridges coverage gaps and restores service continuity. For the 90th percentile of users, capacity gains reach up to 350%, compared to the FIAB-only baseline, confirming the MIAB’s role as an effective on-demand extension in underserved regions, as illustrated in Figure 3. As FIAB density increases, the MIAB deployment’s marginal gains decrease, indicating diminishing returns in well-provisioned areas.

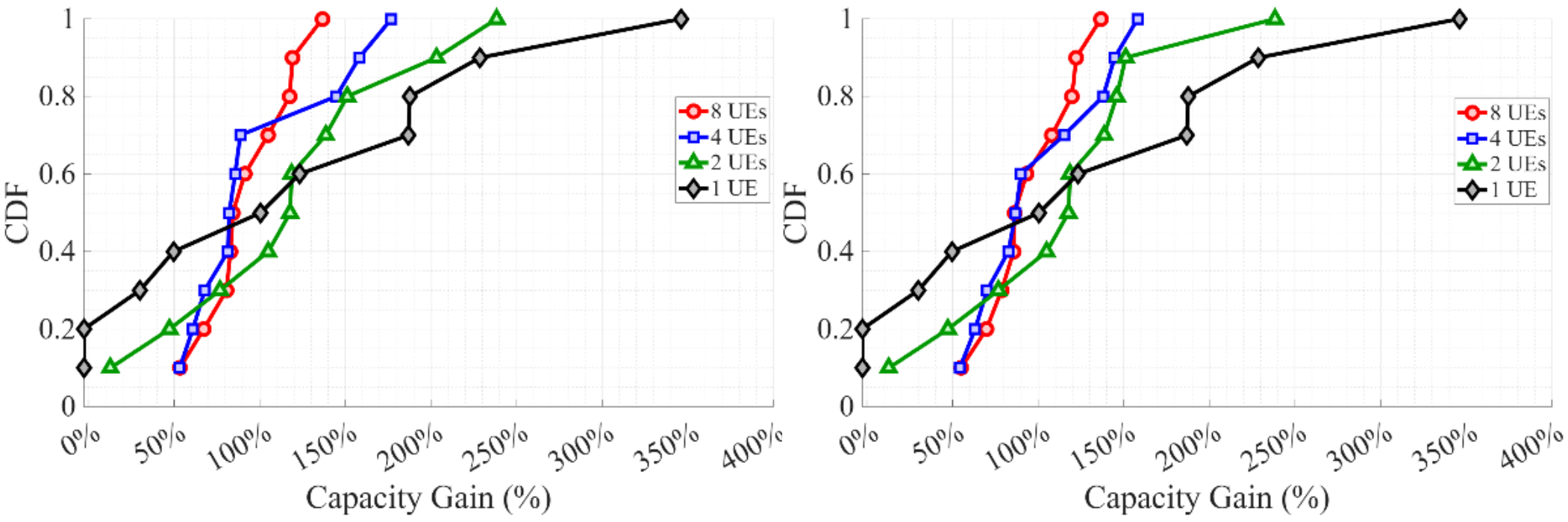

**Figure 3.** Capacity gains achieved through MIAB deployment. Cumulative Distribution Functions (CDFs) of UE capacity gains for varying traffic loads (1 to 8 UEs) show that WRR (left) outperforms RR (right), highlighting the importance of demand-aware resource allocation in obstruction-rich environments.

Metallic container stacks and cranes introduce severe attenuation, as documented in empirical studies and standardised propagation models [1,7]. These structures force many links into NLoS conditions and significantly reduce median RSRP, particularly in the obstructed areas where MIAB gains are most pronounced. Under such conditions, the GA-optimised MIAB placement frequently restores LoS connectivity and recovers a substantial portion of the lost capacity, provided that the association with a FIAB remains feasible. These observations highlight the necessity of deterministic, obstacle-aware optimisation in realistic industrial environments, as simplified statistical blockage models would underestimate degradation and misrepresent achievable performance.

The comparison between RR and WRR schedulers reveals consistent differences in obstruction-rich scenarios. In areas where MIAB assistance is most beneficial, WRR achieves higher aggregate capacity than RR by allocating resource blocks proportionally to user demand and instantaneous channel conditions. RR, while predictable, remains less efficient due to its strictly equal allocation policy.

A key insight concerns the distinction between backhaul and access-link limitations. The MIAB-to-FIAB wireless backhaul at 3.5 GHz remains highly resilient: in approximately 98% of test cases, backhaul capacity exceeds the total traffic demand of the served team, even when accounting for protocol overheads. The primary bottleneck is consistently the access link (MIAB-to-UE), which is more susceptible to three-dimensional shadowing from container stacks. This underscores the importance of optimising MIAB placement to improve access-link quality rather than backhaul performance.

Finally, the experimental calibration confirms that the analytical framework accurately reflects real-world behaviour. Measured throughput aligns closely with the model predictions, with deviations typically within ± 2%. This validates the modelling assumptions and demonstrates that the simulation results are representative of performance achievable with standards-compliant, 6G-ready hardware in a real seaport environment serving both operational teams and background users.

## 4. Conclusions

This work shows that MIAB nodes markedly improve network performance in obstruction-rich seaport environments. Deterministic three-dimensional obstacle modelling, realistic physical-layer characterisation and experimental calibration together provide a reliable basis for optimising mobile infrastructure placement. MIAB deployment delivers substantial capacity gains—up to 350% for the 90th percentile of users in infrastructure-sparse areas—though benefits diminish as fixed infrastructure becomes denser. The access link is identified as the primary bottleneck, as it is highly sensitive to three-dimensional shadowing, whereas the MIAB-to-FIAB backhaul generally provides sufficient capacity. Weighted Round-Robin scheduling consistently outperforms Round-Robin under heterogeneous traffic conditions. Calibration with OpenAirInterface confirms the accuracy of the analytical framework, with deviations typically within ± 2%.

Future work will extend the analysis to dynamic scenarios, including mobility, aerial MIAB nodes and sensing-assisted optimisation.

**Author Contributions:** Conceptualization, P.F.C., A.C. and M.R.; methodology, P.F.C., A.C. and M.R.; software, P.F.C.; validation, P.F.C., A.C. and M.R.; formal analysis, P.F.C.; investigation, P.F.C.; resources, A.C.; data curation, P.F.C.; writing—original draft preparation, P.F.C.; writing—review and editing, A.C. and M.R.; visualization, P.F.C.; supervision, A.C. and M.R.; project administration, A.C. and M.R.; funding acquisition, A.C. and M.R. All authors have read and agreed to the published version of the manuscript.

**Funding:** This work is co-financed by Component 5 - Capitalization and Business Innovation, integrated in the Resilience Dimension of the Recovery and Resilience Plan within the scope of the Recovery and Resilience Mechanism (MRR) of the European Union (EU), framed in the Next Generation EU, for the period 2021–2026, within project NEXUS, with reference 53.

**Institutional Review Board Statement:** Not applicable. This study involved the design, implementation, and evaluation of telecommunications network architectures and software platforms and did not involve human participants, animals, human data, or biological materials.

**Informed Consent Statement:** Not applicable.

**Data Availability Statement:** The data supporting the findings of this study are available from the corresponding author upon reasonable request.

**Conflicts of Interest:** The authors declare no conflicts of interest.